\documentclass[10pt,conference]{IEEEtran}
\IEEEoverridecommandlockouts
\usepackage{cite}
\usepackage{amsmath,amssymb,amsfonts}
\usepackage{graphicx}
\usepackage{textcomp}
\usepackage{xcolor}
\usepackage{booktabs}
\usepackage{hyperref}
\usepackage{listings}
\def\BibTeX{{\rm B\kern-.05em{\sc i\kern-.025em b}\kern-.08em
    T\kern-.1667em\lower.7ex\hbox{E}\kern-.125emX}}

\begin{document}

\title{Beyond AI for Software Engineering: When Agent Skills Leave the Codebase}

\author{
\IEEEauthorblockN{Matteo Vaccargiu}
\IEEEauthorblockA{University of Hohenheim\\
Stuttgart, Germany\\
matteo.vaccargiu@uni-hohenheim.de}
\and
\IEEEauthorblockN{Giuseppe Destefanis}
\IEEEauthorblockA{University College London\\
London, United Kingdom\\
g.destefanis@ucl.ac.uk}
\and
\IEEEauthorblockN{Daniel Graziotin}
\IEEEauthorblockA{University of Hohenheim\\
Stuttgart, Germany\\
graziotin@uni-hohenheim.de}
}

\maketitle

\begin{abstract}
Generative AI reaches people as patients, clients, and citizens, and software agents extend what it does for them through \emph{skills}: natural-language instruction files that tell an agent what to do and when. The skill format was designed for software engineering (SE) tasks and carries none of the review that SE applies to code, yet millions of skill files have appeared on GitHub, and which domains they serve is unknown. If skills encode procedures from medicine or law, the format has reached people who hand professional tasks to agents and who may not be able to check what a skill instructs. We select 253,002 skills from the GitSkills dataset with a domain-keyword filter, classify them into the OECD Fields of Research and Development with zero-shot large language model prompting validated against manual annotation, and compare how widely skills in each field are copied and how often they are revised. We find that (i) 40.8\% of these keyword-selected skills target professional domains outside SE, led by the social sciences, followed by the humanities, medicine, and the natural sciences; (ii) these skills resemble SE skills in structure but, in most fields, are copied to more repositories and revised less often; and (iii) medical skills are the least revised of any field. Skills on GitHub thus carry procedures from professional domains in a format that records no domain review. The format and the practices that could govern it both belong to software engineering; the review must come from the professions.
\end{abstract}


\section{Introduction} \label{sec:intro}
Generative AI reaches a large share of the public: by July~2025, about 10\% of the world's adult population had adopted ChatGPT. Most of its conversations seek practical guidance or information, while programming accounts for a small share of use~\cite{chatterji2025chatgpt}. An analysis of four million Claude conversations found that about 36\% of occupations use AI for at least a quarter of their tasks~\cite{handa2025economictasksperformedai}. This reach brings risk: the World Health Organization warns that inaccurate or incomplete AI output can harm people who rely on it for health decisions~\cite{who2024lmm}. This guidance reaches people as patients, clients, and citizens, and it reaches them fastest where adoption grows fastest, in lower-income countries~\cite{chatterji2025chatgpt}.
 
As users move from asking AI for answers to delegating tasks to agents, these agents extend their behavior through \emph{skills}: folders containing a \texttt{SKILL.md} file whose natural-language instructions tell the agent what to do and when to activate~\cite{agentskills_spec}. Introduced in October~2025 for software engineering tasks, the skill format reached more than 3.7~million files across 282,000 public GitHub repositories within nine months~\cite{gitskills2027}. Skills lack the safeguards that software engineering built for code: no compiler checks them, and they spread by copying folders across repositories and marketplaces, where vetting is limited to automated security scans~\cite{liu2026agentskillswildempirical,holzbauer2026context}.
 
Studies of skills measure how reliably agents select and use them~\cite{liu2026agenticskillsworkwild,ying2026openskillevalautomaticallyauditingopen}, how often they contain security vulnerabilities~\cite{liu2026agentskillswildempirical}, and how AI configuration files drift out of sync with the code they describe~\cite{treude2026contextrotaiassistedsoftware}; none asks which other domains skills serve. If skills encode procedures from medicine, law, or agriculture, the format has reached people who delegate professional tasks to agents and who may lack the training to inspect what a skill instructs. For them, a software engineering format carries professional guidance without peer review, certification, or expiry, and an error in such a skill travels with every copy. Software engineering has met this situation before: end-user programming showed that most programs are written by people without software engineering training, and the field built methods and tools for them~\cite{10.1145/1922649.1922658}. Software engineering designed the format, hosts the files, and owns the review and maintenance practices that could govern them. Whether skills serve those domains, and how they are kept current, is therefore a question the field is positioned to answer.
 
We call skills whose task belongs to software engineering (SE) \emph{SE skills}, and skills whose task belongs to any other field \emph{non-SE skills} (Section~\ref{sec:design}). We ask two questions.
\textbf{RQ1:} What share of agent skills on GitHub targets professional domains outside software engineering?
\textbf{RQ2:} How do non-SE skills differ from SE skills in how widely they are copied and how often they are revised?
The answers decide whether the governance of skills is a software engineering concern alone or one shared with the professions whose procedures the skills carry.

To answer them, we classify 253,002 skills with zero-shot large language model (LLM) prompting grounded in the OECD Fields of Research and Development (FORD) taxonomy~\cite{oecd2015frascati}, validate the labels against manual annotation, and compare how widely skills in each field are copied (\emph{propagation}) and how often they are revised (\emph{maintenance}).

We make two contributions. First, we provide the first measurement of agent skills outside software engineering: 40.8\% of the skills we classify target professional domains such as the social sciences, medicine, and the natural sciences. Second, we show that these skills are copied to more repositories than SE skills yet revised less often, and that medical skills are the least revised field: 72.5\% have a single commit. We release the classified dataset and replication package so that others can extend this measurement.
 
\section{Related Work} \label{sec:related}
 
Liu et al.~\cite{liu2026agenticskillsworkwild} show that agent performance drops when agents must retrieve skills from a pool of 34,000 real-world skills instead of receiving hand-picked ones. Ying et al.~\cite{ying2026openskillevalautomaticallyauditingopen} find that many popular public skills do not consistently outperform agents without skills. Security studies report vulnerabilities across 31,000 marketplace skills~\cite{liu2026agentskillswildempirical} and question how marketplace scanners flag skills as malicious~\cite{holzbauer2026context}. Destefanis~\cite{destefanis2026authoringagentskillssoftwareengineering} argues that a skill is a software artifact that should be versioned and maintained like code, and that a third-party skill should be treated as a software dependency and inspected before reuse. The closest artifacts are agent context files such as \texttt{CLAUDE.md}: they evolve like configuration code through frequent small additions~\cite{10.1145/3840295}, yet 23\% of sampled repositories contain stale code references in them~\cite{treude2026contextrotaiassistedsoftware}. All these studies stay within software development.
 
Reuse by copying is pervasive in software: clones persist and evolve across releases~\cite{kim2005genealogies}. On GitHub, 79\% of 258 million files are clones of other files~\cite{10.1145/3133908}, and copying spreads defects: insecure Stack Overflow snippets reached 15.4\% of 1.3 million Android apps~\cite{7958574}. Skills inherit this dynamic, but they carry instructions in natural language that clone and vulnerability detectors were not built to inspect.
 
Documentation drifts out of sync with the code it describes: a large-scale study of code-comment inconsistencies shows they are common and often introduced when code changes without the comment following~\cite{8813274}. The problem persists for project-level documentation, where developers rank outdated content among the most severe obstacles and LLM-based tools flag README files that need updates~\cite{gao2026doesreadmefileneed}. Shared knowledge goes stale as well: only 20.5\% of obsolete Stack Overflow answers are ever updated~\cite{8669958}. A stale README misleads a reader who can question it; a stale skill instructs an agent that acts on it.
 
End-user software engineers face SE problems such as testing and reuse without SE training~\cite{10.1145/1922649.1922658}. Kosenkov et al.~\cite{KOSENKOV2025107622} map 280 studies on requirements engineering for regulatory compliance and find that only 13.6\% involve both software engineers and legal experts. Elkourdi et al.~\cite{10506964} review HIPAA compliance across the software life cycle and describe it as a critical challenge for practitioners. These works ask how SE can build compliant software \emph{for} regulated domains. We study the inverse case, in which practitioners \emph{from} those domains adopt an SE artifact format that carries none of SE's review or maintenance practices.

\section{Research Design} \label{sec:design}
\subsection{Dataset}
We use GitSkills~\cite{gitskills2027}, a dataset of 3,797,117 \texttt{SKILL.md} files collected from 282,200 public GitHub repositories in July~2026. The dataset groups identical files by content hash into 1,877,981 distinct contents and enriches one representative per group with its full text, parsed front matter, repository metadata, and commit history. We restrict our analysis to the 1,638,942 representatives with a non-empty description, because the description is the text an agent uses to decide whether to load a skill. Each representative is one unit of analysis.

To select skills for classification, we apply a keyword filter derived from the official FORD sub-field descriptors (Frascati Manual 2015~\cite{oecd2015frascati}) to each skill's name and description. Skills matching at least one domain term from any FORD field other than Engineering and Technology form the \emph{candidate set} (253,080 skills). The filter restricts the LLM classification to the 15.4\% of representatives whose name or description names a non-SE domain. To estimate what it misses, we also draw a random control sample of 500 skills from the non-matching pool, for validation only. After excluding 78 candidates that manual review found uninformative (Section~\ref{sec:method-details}), 253,002 skills form the analysis set.

\subsection{Methodology} \label{sec:method-details}
\begin{figure}[t]
\begin{lstlisting}
---
name: pubmed-edirect
description: Search and retrieve literature from PubMed using NCBI's EDirect command-line tools.
[...]
---
[...]
## Quick Start

1. **Install EDirect** (see [INSTALL.md](INSTALL.md))
2. **Try a basic search**:
   ```bash
   esearch -db pubmed -query "CRISPR [TIAB]" | efetch -format abstract
   ```
[...]
## Databases Supported

EDirect supports numerous NCBI databases including:

- `pubmed` - Biomedical literature
- `mesh` - Medical Subject Headings
[...]
\end{lstlisting}
\caption{Excerpt from \texttt{pubmed-edirect}, labeled Medical and Health Sciences. Bracketed ellipses mark omitted lines.}
\label{fig:examples}
\end{figure}
We classify each skill's primary domain into one of the six broad fields of the FORD classification~\cite{oecd2015frascati}. FORD is the international standard for reporting research activity by field and groups disciplines by the content of their subject matter, which gives a published definition of each field for the model and the annotator to apply. We use zero-shot prompting with Claude Sonnet~4.6, 10 skills per request. The prompt presents the six FORD fields with their official definitions and instructs the model to assign the field of the \emph{task} the skill describes, not the technology it uses, or to answer \emph{Ambiguous} when a skill cannot be assigned to a single field. For example, \texttt{pubmed-edirect} (Fig.~\ref{fig:examples}) uses a technical tool for a medical task and belongs to Medical and Health Sciences, whereas \texttt{dicom-conformance-validator} (``DICOM conformance testing and integration skill for medical imaging systems'') performs a software-testing task in a medical context and belongs to Engineering and Technology. We refer to skills labeled Engineering and Technology as \emph{SE skills} and to skills in the other five fields as \emph{non-SE skills}.

One author manually annotates a random sample of 200 skills labeled with a non-SE field, stratified proportional to the frequency of the five non-SE fields, by reading each skill's name and description and assigning the most appropriate FORD field. We translate non-English descriptions with an automated tool before annotation. We measure agreement between manual labels and LLM classification using Cohen's $\kappa$~\cite{landis1977measurement}. We validate two further random samples separately: 20 skills from Agricultural and Veterinary Sciences, because the field is small, and 50 skills labeled Engineering and Technology, to check the SE label. We review the 94 skills labeled Ambiguous manually: 15 receive a definitive label, and we exclude 79 (78 candidates and 1 control skill) as uninformative, such as auto-generated stubs with placeholder descriptions. The prompt and the manual validation files are in the replication package.

We measure propagation by the \emph{copy count}, the number of repositories containing each skill, and maintenance by the \emph{write-once rate}, the proportion of skills with exactly one commit. GitSkills records commit history for every skill in a standard location (e.g., \texttt{.claude/skills/}) and for a size-stratified sample of the others, so the maintenance analysis covers the 23.1\% of classified skills with history. Prior work on agent configuration and infrastructure files uses this proportion as a proxy for maintenance activity~\cite{madatha2026deterministiccontrolplanellm,10.1145/3840295,7962382}. We compare each non-SE field with SE skills using two-sided Mann-Whitney $U$ tests~\cite{mann1947test} for copy count and chi-square tests for write-once rate, with Benjamini-Hochberg (BH) correction for multiple comparisons across the five non-SE fields~\cite{benjamini1995bh}. To rule out that younger files had less time to be revised, we also fit a logistic regression of write-once status on domain, controlling for file age, and repeat it adding the skill's location.

\section{Results} \label{sec:results}
\subsection{Validation}
Manual annotation of the 200 non-SE-labeled skills yields agreement of 82.0\% and Cohen's $\kappa = 0.695$ (substantial agreement~\cite{landis1977measurement}). The primary source of disagreement is over-classification of technical skills with a domain-specific application as Social Sciences (20 of 36 disagreements), so we treat the reported Social Sciences proportion as an upper bound. Overall, 175 of the 200 (87.5\%) are non-SE. Supplementary validation of 20 Agricultural and Veterinary Sciences skills yields 85\% accuracy (17/20). Of the 50 skills labeled Engineering and Technology, 47 of 49 informative skills (95.9\%) are confirmed as SE, and none describe engineering outside software. Correcting each field's count with these validation results gives a non-SE share of 38.1\%. In the control sample of 500 skills without domain terms, the model labels 103 (20.6\%) as non-SE: 95 as Social Sciences or Humanities and the Arts, and 1 as Medical and Health Sciences. The keyword filter therefore misses part of the non-SE population, although some of these labels reflect the same over-classification. It misses few medical skills.

\subsection{RQ1: Domain Distribution}
Of the 253,002 classified skills, 149,725 (59.2\%) belong to Engineering and Technology. The remaining 103,277 (40.8\%) target professional domains outside software engineering. Social Sciences is the largest non-SE field, with 69,541 skills (27.5\% of all classified skills), covering law, economics, marketing, and human resources. Humanities and the Arts (4.6\%), Medical and Health Sciences (4.2\%), Natural Sciences (4.1\%), and Agricultural and Veterinary Sciences (0.4\%) follow. Only 17 of the 58,421 skills with commit history have a first commit before the format's release in October~2025. Non-SE skills are present from the release month onward: they make up 25.4\% of new skills in October~2025, when Medical and Health Sciences skills first appear, and Agricultural and Veterinary Sciences skills follow in November~2025. Since then, the non-SE share of new skills has stayed between 25\% and 37\% per month, with no significant trend (Spearman $\rho = 0.29$, $p = 0.43$, over the ten months with at least 50 new skills).

\subsection{RQ2: Propagation and Maintenance}
Non-SE and SE skills are similar in structure: median body size 6,579 vs.\ 6,070 characters, script bundling rate 13.7\% vs.\ 13.3\%, front-matter validity 99.1\% vs.\ 99.0\%.

\begin{figure}[t]
  \centering
  \includegraphics[width=0.72\columnwidth]{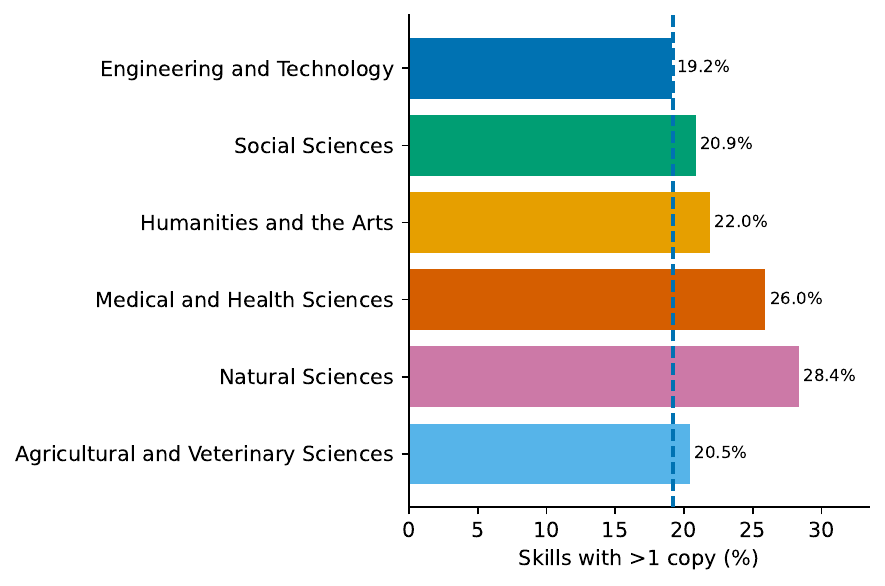}
  \caption{Skills with more than one copy by field. Dashed line: SE skills (19.2\%). All differences significant after Benjamini-Hochberg correction except Agricultural and Veterinary Sciences.}
  \label{fig:propagation}
\end{figure}

Every non-SE field has a larger share of skills found in more than one repository than SE skills (Fig.~\ref{fig:propagation}), and every field except Agricultural and Veterinary Sciences also has a higher mean copy count than SE skills (1.91), led by Natural Sciences (2.56) and Medical and Health Sciences (2.22). These differences remain significant after BH correction ($p < 0.001$); Agricultural and Veterinary Sciences (1.50) does not differ from SE skills ($p = 0.959$).

\begin{figure}[t]
  \centering
  \includegraphics[width=0.72\columnwidth]{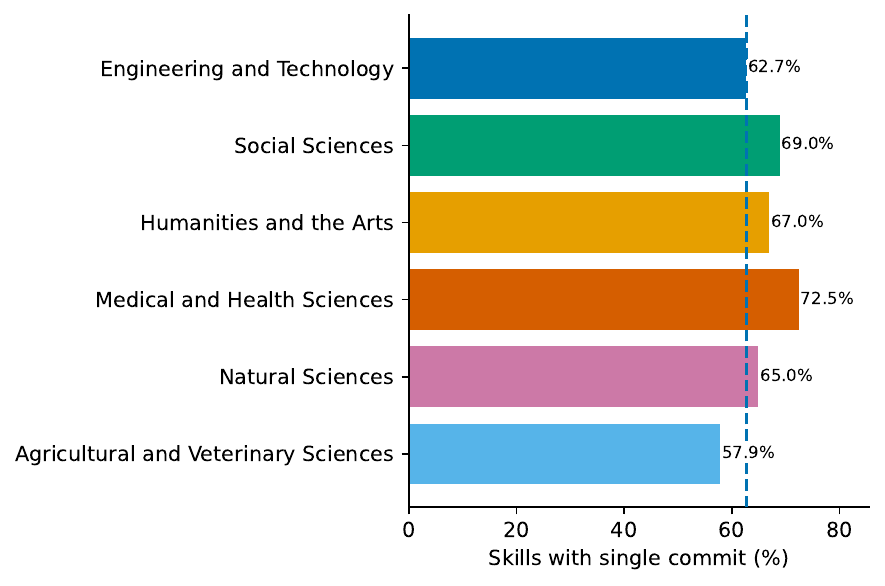}
  \caption{Write-once rate by field. Dashed line: SE skills (62.7\%). Social Sciences, Humanities and the Arts, and Medical and Health Sciences are significantly higher ($p < 0.001$, Benjamini-Hochberg corrected).}
  \label{fig:maintenance}
\end{figure}

Among the 58,421 skills with commit history (26.1\% of SE skills and 14.8--22.8\% in the non-SE fields, whose skills sit less often in standard locations), Medical and Health Sciences (72.5\%), Social Sciences (69.0\%), and Humanities and the Arts (67.0\%) all have write-once rates significantly above SE skills (62.7\%, $p < 0.001$ after BH correction); Medical and Health Sciences has the highest rate of any field (Fig.~\ref{fig:maintenance}). Natural Sciences and Agricultural and Veterinary Sciences do not differ significantly from SE skills. A logistic regression controlling for file age confirms the pattern: relative to SE skills, the odds of a single commit are 1.62 times higher for Medical and Health Sciences, 1.33 for Social Sciences, and 1.21 for Humanities and the Arts (all $p < 0.001$ after BH correction); Natural Sciences also reaches significance (1.12, $p = 0.03$). When we add the skill's location to the regression, these odds ratios change by at most 0.02 and remain significant, so the differences in history coverage do not account for the pattern.

\section{Discussion} \label{sec:discussion}

Non-SE skills are 40.8\% of the keyword-selected skills (RQ1). Medical skills combine wide copying with the highest write-once rate of any field (RQ2). The format therefore carries procedures from medicine, law, and other professions, and the risks named in the introduction apply wherever agents load these skills.

Outdated documentation slows developers down~\cite{gao2026doesreadmefileneed}, but a developer can notice the problem and check the code; an agent that loads a stale skill follows its instructions. Clinical guidelines change as evidence accumulates, and statutes change across jurisdictions. A medical or legal skill that is written once and copied many times can carry outdated guidance into every repository that reuses it. Our data show the conditions for this risk, not the risk itself. The skill format does not mark a skill as clinical or legal, does not ask for domain review, and does not record when the content should be checked again. A medical skill is therefore treated exactly like a deployment script.

Software engineering already has practices for this problem, developed for code: pinned versions for shared components, consistency checks for documentation, and review before reuse. Recent work proposes applying them to agent configuration files~\cite{treude2026contextrotaiassistedsoftware,madatha2026deterministiccontrolplanellm}, and the same transfer is possible for skills. To \emph{identify} such skills, a skill could declare its field and a review date, and tools could flag skills whose sources have changed~\cite{gao2026doesreadmefileneed,treude2026contextrotaiassistedsoftware}; to \emph{assess} them, skill marketplaces could involve domain experts in reviewing skills for regulated fields; and to \emph{correct} them, a skill that declares its source can be fixed once upstream, as dependency updates do for code. Governance of skills is therefore shared: software engineering supplies the mechanisms, as it did for end-user programmers, and the professions supply the review.

\section{Limitations} \label{sec:limitations}
Our classification relies on a single LLM (Claude Sonnet~4.6), and one author validates it, so we cannot measure agreement between models or between annotators. The SE label is an approximation: the Engineering and Technology field also covers engineering outside software, although none of the 50 validated SE skills falls in that group. The model tends to label technical skills with a domain-specific application as Social Sciences, so the Social Sciences share is an upper bound (Section~\ref{sec:results}). The keyword filter misses part of the non-SE population (Section~\ref{sec:results}), so the absolute number of non-SE skills on GitHub is likely higher than the one we report. Copy count and write-once rate are proxies: a copy does not show that an agent uses the skill, a skill with one commit may need no update, and a revised skill may still be outdated. Finally, GitSkills covers public repositories during the format's early adoption period, and patterns may change as the ecosystem matures.

\section{Data Availability} \label{sec:replication-package}
The full replication package is available at \url{https://figshare.com/s/2bcbc9b49085ffb167e9}.

\section{Conclusions} \label{sec:conclusions}

Agent skills carry procedures from professional domains through a format that software engineering designed and that records no professional review. The questions that follow belong to both. Whether a clinical or legal skill gives sound advice is unknown, and answering it requires domain experts to audit skill content against current guidelines and statutes, starting with the medical skills that are copied widely and revised least. Who writes non-SE skills, and with what training, decides which end-user support transfers; the repository metadata in GitSkills allows this study. What an agent does when it loads a stale skill can be tested with pairs of current and outdated instructions. The non-SE share across all 1.6 million skill descriptions, beyond the keyword-filtered set studied here, remains to be measured. The mechanisms proposed in the discussion (Section~\ref{sec:discussion}), field declarations, review dates, and staleness checks, then need to be built and evaluated with skill platforms. The ecosystem will set its norms with or without software engineering, and until it does, the people who receive a skill's guidance through an agent bear the cost of any errors it contains.

\section*{Acknowledgment} \label{sec:ack}
The authors used Claude Code to improve writing and to prepare an initial set of analysis scripts. They reviewed, edited, and revised all generated content and take full responsibility for the final manuscript. This work has been partially supported by the Hector Stiftung.

\bibliographystyle{IEEEtran}
\bibliography{biblio}

\begin{thebibliography}{10}
\providecommand{\url}[1]{#1}
\csname url@samestyle\endcsname
\providecommand{\newblock}{\relax}
\providecommand{\bibinfo}[2]{#2}
\providecommand{\BIBentrySTDinterwordspacing}{\spaceskip=0pt\relax}
\providecommand{\BIBentryALTinterwordstretchfactor}{4}
\providecommand{\BIBentryALTinterwordspacing}{\spaceskip=\fontdimen2\font plus
\BIBentryALTinterwordstretchfactor\fontdimen3\font minus
  \fontdimen4\font\relax}
\providecommand{\BIBforeignlanguage}[2]{{%
\expandafter\ifx\csname l@#1\endcsname\relax
\typeout{** WARNING: IEEEtran.bst: No hyphenation pattern has been}%
\typeout{** loaded for the language `#1'. Using the pattern for}%
\typeout{** the default language instead.}%
\else
\language=\csname l@#1\endcsname
\fi
#2}}
\providecommand{\BIBdecl}{\relax}
\BIBdecl

\bibitem{chatterji2025chatgpt}
A.~Chatterji, T.~Cunningham, D.~J. Deming, Z.~Hitzig, C.~Ong, C.~Y. Shan, and
  K.~Wadman, ``How people use {ChatGPT},'' National Bureau of Economic
  Research, NBER Working Paper 34255, 2025.

\bibitem{handa2025economictasksperformedai}
\BIBentryALTinterwordspacing
K.~Handa, A.~Tamkin, M.~McCain, S.~Huang, E.~Durmus, S.~Heck, J.~Mueller,
  J.~Hong, S.~Ritchie, T.~Belonax, K.~K. Troy, D.~Amodei, J.~Kaplan, J.~Clark,
  and D.~Ganguli, ``Which economic tasks are performed with ai? evidence from
  millions of claude conversations,'' 2025. [Online]. Available:
  \url{https://arxiv.org/abs/2503.04761}
\BIBentrySTDinterwordspacing

\bibitem{who2024lmm}
{World Health Organization}, \emph{Ethics and Governance of Artificial
  Intelligence for Health: Guidance on Large Multi-Modal Models}.\hskip 1em
  plus 0.5em minus 0.4em\relax Geneva: World Health Organization, 2024.

\bibitem{agentskills_spec}
\BIBentryALTinterwordspacing
Anthropic, ``Agent skills,'' Claude API documentation, 2025. [Online].
  Available:
  \url{https://platform.claude.com/docs/en/agents-and-tools/agent-skills/overview}
\BIBentrySTDinterwordspacing

\bibitem{gitskills2027}
G.~Destefanis, D.~Graziotin, M.~Vaccargiu, and M.~Ortu, ``{GitSkills}: {A}
  dataset of agent skills on {GitHub},'' in \emph{Proceedings of the 24th
  International Conference on Mining Software Repositories (MSR'27)}.\hskip 1em
  plus 0.5em minus 0.4em\relax New York, NY, USA: ACM, 2027, to appear.
  Preprint: arXiv:2608.10906.

\bibitem{liu2026agentskillswildempirical}
\BIBentryALTinterwordspacing
Y.~Liu, W.~Wang, R.~Feng, Y.~Zhang, G.~Xu, G.~Deng, Y.~Li, and L.~Zhang,
  ``Agent skills in the wild: An empirical study of security vulnerabilities at
  scale,'' 2026. [Online]. Available: \url{https://arxiv.org/abs/2601.10338}
\BIBentrySTDinterwordspacing

\bibitem{holzbauer2026context}
Holzbauer \emph{et~al.}, ``Context matters: Repository-aware security analysis
  of the agent skill ecosystem,'' in \emph{Agent Skills '26 Workshop, ACM
  Conference on AI and Agentic Systems}, San Jos{\'e}, CA, USA, 2026, to
  appear. Preprint: arXiv:2603.16572.

\bibitem{liu2026agenticskillsworkwild}
\BIBentryALTinterwordspacing
Y.~Liu, J.~Ji, L.~An, T.~Jaakkola, Y.~Zhang, and S.~Chang, ``How well do
  agentic skills work in the wild: Benchmarking llm skill usage in realistic
  settings,'' 2026. [Online]. Available: \url{https://arxiv.org/abs/2604.04323}
\BIBentrySTDinterwordspacing

\bibitem{ying2026openskillevalautomaticallyauditingopen}
\BIBentryALTinterwordspacing
J.~Ying, B.~Ai, W.~Tang, S.~Liu, and Y.~Cao, ``Openskilleval: Automatically
  auditing the open skill ecosystem for llm agents,'' 2026. [Online].
  Available: \url{https://arxiv.org/abs/2605.23657}
\BIBentrySTDinterwordspacing

\bibitem{treude2026contextrotaiassistedsoftware}
\BIBentryALTinterwordspacing
C.~Treude and S.~Baltes, ``Context rot in ai-assisted software development:
  Repurposing documentation consistency for ai configuration artifacts,'' 2026.
  [Online]. Available: \url{https://arxiv.org/abs/2606.09090}
\BIBentrySTDinterwordspacing

\bibitem{10.1145/1922649.1922658}
\BIBentryALTinterwordspacing
A.~J. Ko, R.~Abraham, L.~Beckwith, A.~Blackwell, M.~Burnett, M.~Erwig,
  C.~Scaffidi, J.~Lawrance, H.~Lieberman, B.~Myers, M.~B. Rosson, G.~Rothermel,
  M.~Shaw, and S.~Wiedenbeck, ``The state of the art in end-user software
  engineering,'' \emph{ACM Comput. Surv.}, vol.~43, no.~3, Apr. 2011. [Online].
  Available: \url{https://doi.org/10.1145/1922649.1922658}
\BIBentrySTDinterwordspacing

\bibitem{oecd2015frascati}
{OECD}, \emph{Frascati Manual 2015: Guidelines for Collecting and Reporting
  Data on Research and Experimental Development}, ser. The Measurement of
  Scientific, Technological and Innovation Activities.\hskip 1em plus 0.5em
  minus 0.4em\relax Paris: OECD Publishing, 2015.

\bibitem{destefanis2026authoringagentskillssoftwareengineering}
\BIBentryALTinterwordspacing
G.~Destefanis, ``Authoring agent skills: A software-engineering approach,''
  2026. [Online]. Available: \url{https://arxiv.org/abs/2607.25032}
\BIBentrySTDinterwordspacing

\bibitem{10.1145/3840295}
\BIBentryALTinterwordspacing
W.~Chatlatanagulchai, H.~Li, Y.~Kashiwa, B.~Reid, K.~Thonglek, P.~Leelaprute,
  A.~Rungsawang, B.~Manaskasemsak, B.~Adams, A.~E. Hassan, and H.~Iida, ``Agent
  readmes: An empirical study of context files for agentic coding,'' \emph{ACM
  Trans. Softw. Eng. Methodol.}, Sep. 2026, just Accepted. [Online]. Available:
  \url{https://doi.org/10.1145/3840295}
\BIBentrySTDinterwordspacing

\bibitem{kim2005genealogies}
M.~Kim, V.~Sazawal, D.~Notkin, and G.~C. Murphy, ``An empirical study of code
  clone genealogies,'' in \emph{Proceedings of the 10th European Software
  Engineering Conference held jointly with the 13th ACM SIGSOFT International
  Symposium on Foundations of Software Engineering (ESEC/FSE)}.\hskip 1em plus
  0.5em minus 0.4em\relax ACM, 2005, pp. 187--196.

\bibitem{10.1145/3133908}
\BIBentryALTinterwordspacing
C.~V. Lopes, P.~Maj, P.~Martins, V.~Saini, D.~Yang, J.~Zitny, H.~Sajnani, and
  J.~Vitek, ``D{\'e}j{\`a}vu: a map of code duplicates on github,'' \emph{Proc.
  ACM Program. Lang.}, vol.~1, no. OOPSLA, Oct. 2017. [Online]. Available:
  \url{https://doi.org/10.1145/3133908}
\BIBentrySTDinterwordspacing

\bibitem{7958574}
F.~Fischer, K.~Böttinger, H.~Xiao, C.~Stransky, Y.~Acar, M.~Backes, and
  S.~Fahl, ``Stack overflow considered harmful? the impact of copy\&paste on
  android application security,'' in \emph{2017 IEEE Symposium on Security and
  Privacy (SP)}, 2017, pp. 121--136.

\bibitem{8813274}
F.~Wen, C.~Nagy, G.~Bavota, and M.~Lanza, ``A large-scale empirical study on
  code-comment inconsistencies,'' in \emph{2019 IEEE/ACM 27th International
  Conference on Program Comprehension (ICPC)}, 2019, pp. 53--64.

\bibitem{gao2026doesreadmefileneed}
\BIBentryALTinterwordspacing
H.~Gao, H.~Y. Lin, C.~Treude, G.~Gay, and M.~Zahedi, ``Does my readme file need
  to be updated? exploring llm-based readme maintenance,'' 2026. [Online].
  Available: \url{https://arxiv.org/abs/2603.00489}
\BIBentrySTDinterwordspacing

\bibitem{8669958}
H.~Zhang, S.~Wang, T.-H. Chen, Y.~Zou, and A.~E. Hassan, ``An empirical study
  of obsolete answers on stack overflow,'' \emph{IEEE Transactions on Software
  Engineering}, vol.~47, no.~4, pp. 850--862, 2021.

\bibitem{KOSENKOV2025107622}
\BIBentryALTinterwordspacing
O.~Kosenkov, P.~Elahidoost, T.~Gorschek, J.~Fischbach, D.~Mendez,
  M.~Unterkalmsteiner, D.~Fucci, and R.~Mohanani, ``Systematic mapping study on
  requirements engineering for regulatory compliance of software systems,''
  \emph{Information and Software Technology}, vol. 178, p. 107622, 2025.
  [Online]. Available:
  \url{https://www.sciencedirect.com/science/article/pii/S0950584924002271}
\BIBentrySTDinterwordspacing

\bibitem{10506964}
F.~Elkourdi, C.~Wei, L.~Xiao, Z.~YU, and O.~Asan, ``Exploring current practices
  and challenges of hipaa compliance in software engineering: Scoping review,''
  \emph{IEEE Open Journal of Systems Engineering}, vol.~2, pp. 94--104, 2024.

\bibitem{landis1977measurement}
\BIBentryALTinterwordspacing
J.~R. Landis and G.~G. Koch, ``The measurement of observer agreement for
  categorical data,'' \emph{Biometrics}, vol.~33, no.~1, pp. 159--174, 1977.
  [Online]. Available: \url{http://www.jstor.org/stable/2529310}
\BIBentrySTDinterwordspacing

\bibitem{madatha2026deterministiccontrolplanellm}
\BIBentryALTinterwordspacing
P.~Madatha, ``A deterministic control plane for llm coding agents,'' 2026.
  [Online]. Available: \url{https://arxiv.org/abs/2606.26924}
\BIBentrySTDinterwordspacing

\bibitem{7962382}
J.~Cito, G.~Schermann, J.~E. Wittern, P.~Leitner, S.~Zumberi, and H.~C. Gall,
  ``An empirical analysis of the docker container ecosystem on github,'' in
  \emph{2017 IEEE/ACM 14th International Conference on Mining Software
  Repositories (MSR)}, 2017, pp. 323--333.

\bibitem{mann1947test}
\BIBentryALTinterwordspacing
H.~B. Mann and D.~R. Whitney, ``On a test of whether one of two random
  variables is stochastically larger than the other,'' \emph{The Annals of
  Mathematical Statistics}, vol.~18, no.~1, pp. 50--60, 1947. [Online].
  Available: \url{http://www.jstor.org/stable/2236101}
\BIBentrySTDinterwordspacing

\bibitem{benjamini1995bh}
\BIBentryALTinterwordspacing
Y.~Benjamini and Y.~Hochberg, ``Controlling the false discovery rate: A
  practical and powerful approach to multiple testing,'' \emph{Journal of the
  Royal Statistical Society: Series B (Methodological)}, vol.~57, no.~1, pp.
  289--300, 1995. [Online]. Available:
  \url{https://rss.onlinelibrary.wiley.com/doi/abs/10.1111/j.2517-6161.1995.tb02031.x}
\BIBentrySTDinterwordspacing

\end{thebibliography}

\end{document}